\documentclass[reprint,superscriptaddress,amsmath,amssymb,aps,prl]{revtex4-2}

\usepackage{graphicx}
\usepackage{dcolumn}
\usepackage{bm}

\begin{document}
\title{Transverse mode interaction and phase locking in a self-chaotic semiconductor laser}

\author{Yohann G. Sanvert}
\email{yohann.sanvert@centralesupelec.fr}
\affiliation{Université de Lorraine, CentraleSupélec, LMOPS EA-4423, 57070 Metz, France}
\affiliation{Chaire Photonique, LMOPS EA-4423, CentraleSupélec, 57070 Metz, France}

\author{Stefan Bittner}
\affiliation{Université de Lorraine, CentraleSupélec, LMOPS EA-4423, 57070 Metz, France}
\affiliation{Chaire Photonique, LMOPS EA-4423, CentraleSupélec, 57070 Metz, France}

\author{Marc Sciamanna}
\affiliation{Université de Lorraine, CentraleSupélec, LMOPS EA-4423, 57070 Metz, France}
\affiliation{Chaire Photonique, LMOPS EA-4423, CentraleSupélec, 57070 Metz, France}

\begin{abstract}
Free-running broad-area vertical cavity surface emitting lasers can exhibit chaos due to nonlinear mode interactions. However, how transverse mode (TM) interactions manifest in the properties of chaotic dynamics remains unclear. Here, by means of a time-domain heterodyne technique, we reveal that dominant frequencies underlying chaos arise from beating between TMs with different spatial orientations and polarizations. Surprisingly, the narrow linewidth of some beat notes reveal spontaneous phase locking which we confirm by phase reconstruction of the individual modes. Our observations highlight the coexistence of collective phase synchronization and chaos, and suggest routes to engineer VCSELs to enhance or suppress chaos.
\end{abstract}

\maketitle
\indent
Chaos in semiconductor lasers (SLs) can arise not only from external perturbations but also intrinsically through nonlinear interactions among the different degrees of freedom of the laser \cite{sciamanna2015physics,virte2013deterministic,xiao2023self,mercadier2025chaos}. Such self-chaotic lasers (SCLs), in which complex dynamics emerge in free-running operation, are particularly attractive for applications like random number generation (RNG) \cite{xiao2023self,sanvert2026random,lu2025shaping,lu2024parallel} and chaos synchronization \cite{mercadier2026synchronization}. Their chaotic behavior can originate from nonlinear interactions involving modes with different polarization state and/or transverse profile \cite{virte2013deterministic,virte2013bifurcation,xiao2023self,sanvert2026random,mercadier2025chaos,sanvert2025polarization,lu2025shaping,lu2024parallel}.\\
\indent
Besides enabling simpler and more compact architectures for chaos applications \cite{sciamanna2015physics}, SCLs allow investigating the intrinsic mode interactions responsible for complex nonlinear dynamics. Identifying these mechanisms is important not only from a fundamental perspective, but also for controlling the properties of the resulting chaos, or suppressing it when stable laser operation is desired. Both the emergence of nonlinear dynamics from transverse mode (TM) interactions in multimode edge-emitting lasers \cite{fischer1996complex,Hess1996a,bittner2018suppressing,uhlig2024mode,uhlig2023characterization} and from polarization competition in single-mode VCSELs have been extensively investigated \cite{virte2013deterministic,virte2013bifurcation}, however, the combined role of transverse and polarization degrees of freedom in multimode VCSELs remains little understood. In particular, recent experiments and simulations have shown that chaos in broad-area VCSELs (BA-VCSELs) can emerge from the interplay between TMs with different polarization states \cite{bittner2022complex,mercadier2025chaos,sanvert2025polarization}. However, the exact role of individual lasing modes and their interaction in creating the chaotic dynamics remains unexplored.\\
\begin{figure}[!t]
	\centering
	\includegraphics[width=\columnwidth]{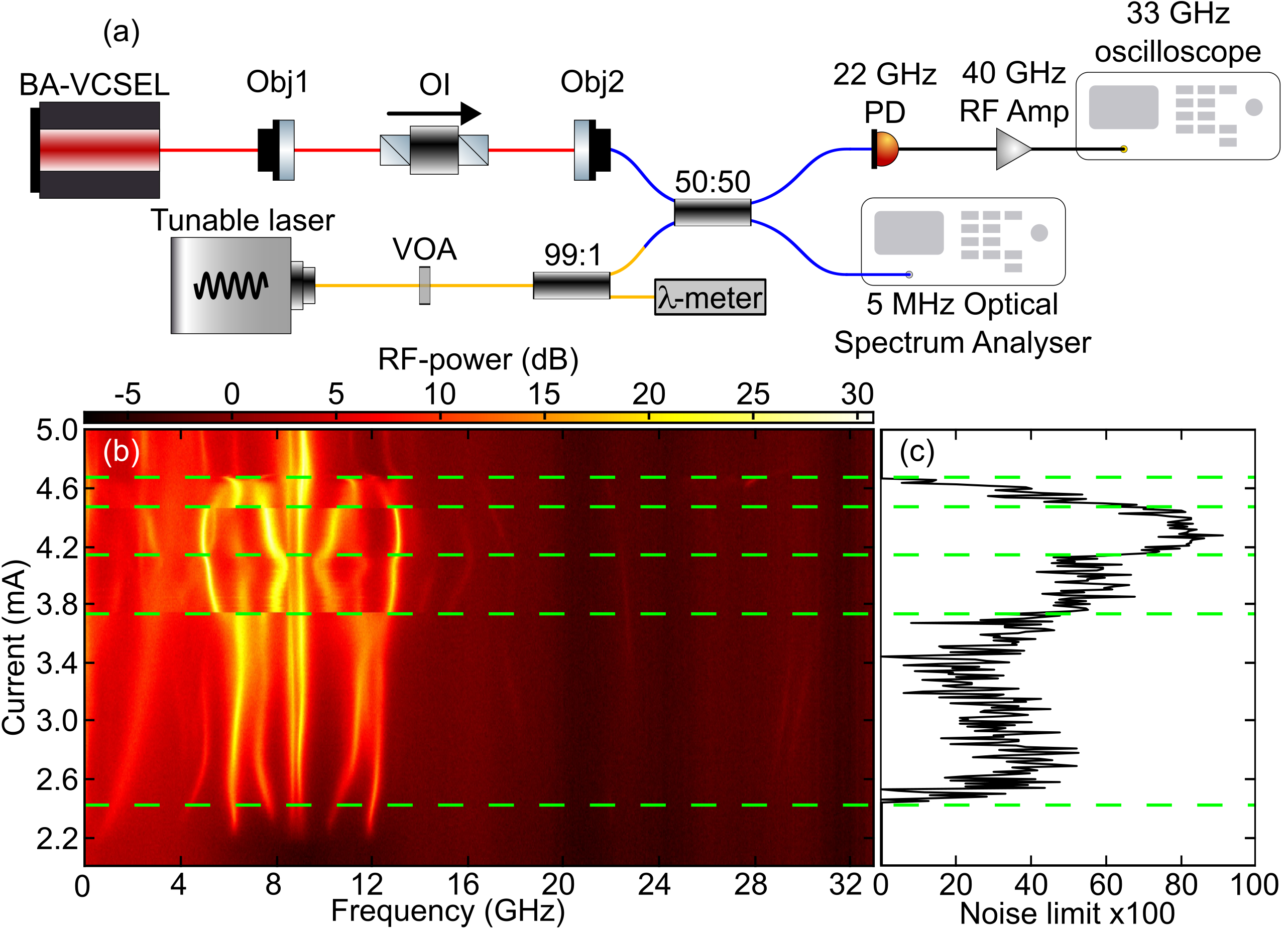}
	\caption{(a) Experimental setup. Obj1, $40\times$ objective (NA = 0.6); Obj2, $20\times$ objective (NA = 0.5); OI, optical isolator; PD, photodetector; RF Amp, RF amplifier; VOA, variable optical attenuator; $\lambda$-meter, wavelength meter. Free-space beams are shown in red, single-mode (multimode) fibers in yellow (blue), and coaxial cables in black. (b) RF-spectra between 2.0 and 5.0~mA. The OI input polarizer is set at 45° relative to the two orthogonal polarization axes. (c)~Noise-titration results with a depth of 13 is used in the algorithm.}
	\label{Figure1}
\end{figure}
\begin{figure*}[!t]
	\centering
	\includegraphics[width=\textwidth]{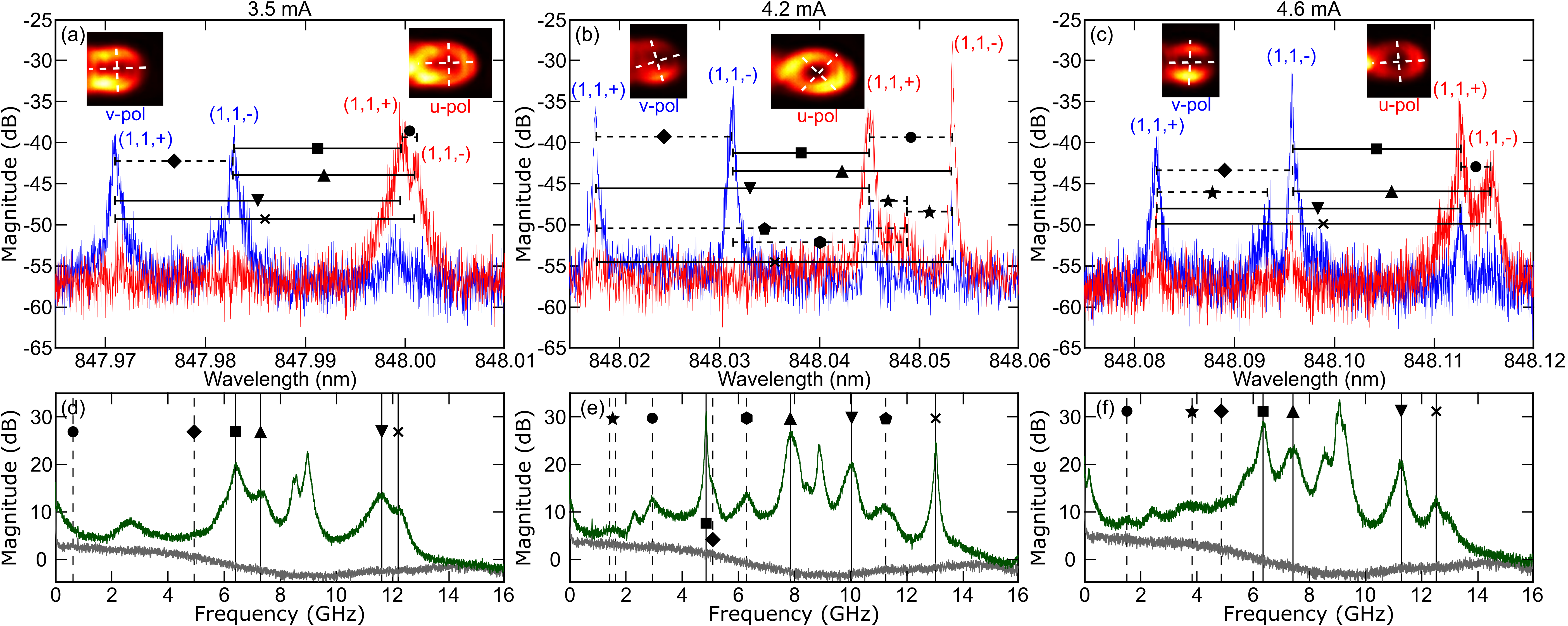}
	\caption{(a-c) Optical spectra limited to the group of LP$_{11}$ modes at 3.5, 4.2, and 4.6~mA, respectively. Insets show the spatial profiles of the two polarizations measured with a Czerny-Turner spectrometer where intensity goes from black to white; white dashed lines indicate the symmetry axes of the modes. (d-f) Corresponding RF-spectra (green) and detector noise (gray). The horizontal black lines in (a-c) indicate the frequency splittings of different mode pairs, where solid lines connect modes of the same transverse order and different polarizations whereas dashed lines connect any other mode pairs. These frequency splittings are indicated in (d-f) by vertical lines.}
	\label{Figure2}
\end{figure*}
\indent
On the other hand, measurements in multimode SLs, including quantum-well, quantum-dot, and quantum-cascade lasers, have revealed that intrinsic nonlinear interactions between modes can produce spontaneous collective phase or intensity dynamics \cite{bittner2025spontaneous,kazakov2024cluster,furfaro2004mode,uhlig2024mode,yacomotti2004dynamics,uhlig2023characterization,tanguy2006synchronization,wojcik2011self}. These observations highlight the possibility of collective modal organization in multimode SLs leading to phase locking or inphase and antiphase intensity dynamics. While inphase and antiphase intensity dynamics were observed in chaotic lasers \cite{arahata2015inphase,sciamanna2003nonlinear}, the coexistence of phase locking and chaotic dynamics was never observed for a SL.\\
\indent
Here, we combine high-resolution measurements of optical and RF-spectra and spatio-spectral measurements with a recently developed heterodyne technique \cite{bittner2025spontaneous} to investigate the relations between modal organization, phase correlations and chaotic dynamics. With modal organization we refer to the spatial profiles (including orientations) and polarization states of the modes and the frequency spacings between them, which are the properties that determine their interaction and the resulting laser dynamics. By identifying the optical modes causing the RF beat notes, we reveal how the modal interactions evolve with injection current and identify an abrupt change of modal organization associated with chaotic dynamics. Time-resolved phase reconstructions further reveal that this transition is accompanied by the emergence of phase locking between certain lasing modes, including correlated and anticorrelated mode pairs. These observations establish a direct connection between modal organization, collective phase dynamics, and chaos in a free-running multimode SL.\\
\indent
Figure~\ref{Figure1}(a) shows the experimental setup. The system under study is a BA-VCSEL with a circular aperture ($\varnothing = 15~\mu$m, Frankfurt Laser Company FL85-F1P1NAC) pumped through a ring contact with a threshold of 2~mA \cite{sanvert2026random,mercadier2025chaos,bittner2022complex}. The laser beam is collimated with a 40x microscope objective. It can exhibit more than 12 TMs depending on the current. Lasing modes feature two linear, orthogonal polarization states, called u- and v-polarization, where u- (v-) polarized modes have longer (shorter) wavelengths due to birefringence. The dominant polarization state changes with pump current \cite{mercadier2025chaos, bittner2022complex}. An optical isolator (OI) prevents back-reflection of the light into the VCSEL to only measure the intrinsic dynamics of the laser. It also selects the detected polarization axis. The beam is coupled into a multimode fiber (MMF) with a 20x microscope objective. The signals from the VCSEL and the tunable reference laser (TL) (Toptica DL pro with Diode AR 860 nm) are superimposed via a MMF coupler (Thorlabs TM50R5F2B) on a photodetector (Newport 1484-A-50, 22~GHz) connected to a RF amplifier (SHF S824A, 40 GHz, 26 dB) and an oscilloscope (Tektronix DPO70000SX, 33~GHz, 100~GS/s). The wavelength of the TL is monitored with a wavelength meter and its signal can be suppressed with a variable optical attenuator. Furthermore, the spectra of the VCSEL are measured with a 5~MHz resolution optical spectrum analyzer (OSA).\\
\indent
Figure~\ref{Figure1}(b) shows the RF-spectra of the BA-VCSEL for currents from 2.0 to 5.0~mA. For these measurements, the input polarizer of the OI is at 45° relative to both u- and v-polarization axes. Next, we characterize the chaotic dynamics using the noise titration technique \cite{poon2001titration,sanvert2026random,mercadier2025chaos} and report the so-called noise limit (NL) in Fig.~\ref{Figure1}(c). The noise titration of chaos compares the prediction of the recorded time series by linear and nonlinear autoregressive models while progressively adding noise of increasing amplitude to the experimental time series. The NL is defined as the smallest added noise level for which the linear model begins to outperform the nonlinear one. Therefore, a high NL indicates that the dynamics is governed by deterministic chaos \cite{poon2001titration,sanvert2026random,mercadier2025chaos}.\\
\indent
In Fig.~\ref{Figure1}(c), we can identify four distinct chaotic zones delimited by green dashed lines. In particular, around 4.2~mA, the NL almost reaches 100\%. Interestingly, each zone in Fig.~\ref{Figure1}(c) corresponds to qualitative changes in the RF spectrum shown in Fig.~\ref{Figure1}(b).\\
\indent
Figures~\ref{Figure2}(a-c) show the optical spectra of the BA-VCSEL for 3.5, 4.2 and 4.6~mA measured with 5~MHz resolution. In this range of currents, there are up to 18 lasing modes, and an extended analysis of all modes at 4.2~mA is shown in Appendix~\ref{AppendixA}. Here we concentrate on the LP$_{11}$ transverse mode group, which consists of four passive cavity modes (two spatial orientations and two polarization states). For example, with (1,1,+,u) we denote the LP$_{11}$ mode with + orientation (symmetric field with respect to the horizontal symmetry axis) and u-polarization. The black solid (dashed) lines indicate the frequency splittings between modes of the same TM group with different polarization (other mode pairs), and each mode pair is identified with a specific symbol. Figures~\ref{Figure2}(d-f) show the corresponding RF-spectra, where the frequency splittings from Figs.~\ref{Figure2}(a-c) are indicated by vertical lines. We find that all the peaks in the RF-spectrum correspond to frequency spacings between optical modes, meaning they are caused by mode beating \cite{rimoldi2026near}. We emphasize that the beat notes are intrinsic to the VCSEL dynamics since they also appear in the RF-spectra measured with u- and v-polarization (see Appendix~\ref{AppendixB}). But it is worth mentioning that the RF-spectra in the chaotic regions have a baseline well above the measurement noise. This means that while the beat notes are the dominant contribution, there are further contributions over the whole frequency range that contribute to the chaotic dynamics. \\
\indent 
We find that the change in the dynamics at 3.75~mA in Fig.~\ref{Figure1}(b) corresponds to the increase of the orientation frequency splitting (OFS) between the (1,1,+,u) and (1,1,-,u) modes (circle symbol). This increase is caused by the spatial rotation of both polarization states that can be observed in the insets of Figs.~\ref{Figure1}(a-c). Indeed, while the symmetry axes of the (1,1,v) modes change by a few degrees, the (1,1,u) orientation rotates by 45$^\circ$. Thus, in this current region, the symmetry axes of u- and v-polarized modes are no longer the same [see Fig.~\ref{Figure2}(b)], in contrast to before and after this region. The change in the OFS from 0.8~GHz to 3~GHz is accompanied by a corresponding change of the beat notes in the RF-spectrum. Furthermore, the rotations of the LP$_{11}$ modes coincide exactly with an increase in the NL from 30 to 60\% [Fig.~\ref{Figure1}(c)], indicating a qualitative change in the chaotic dynamics. \\
\indent
Finally, for 4.2 and 4.6~mA, peaks of smaller amplitude emerge in the optical spectra around the main modes of the LP$_{11}$ group. We interpret these peaks as sidebands originating from four-wave mixing \cite{rimoldi2026near}. More of these sidebands probably exist but the limited dynamic range of the OSA likely hides them. \\
\begin{figure}[!t]
	\centering
	\includegraphics[width=\columnwidth]{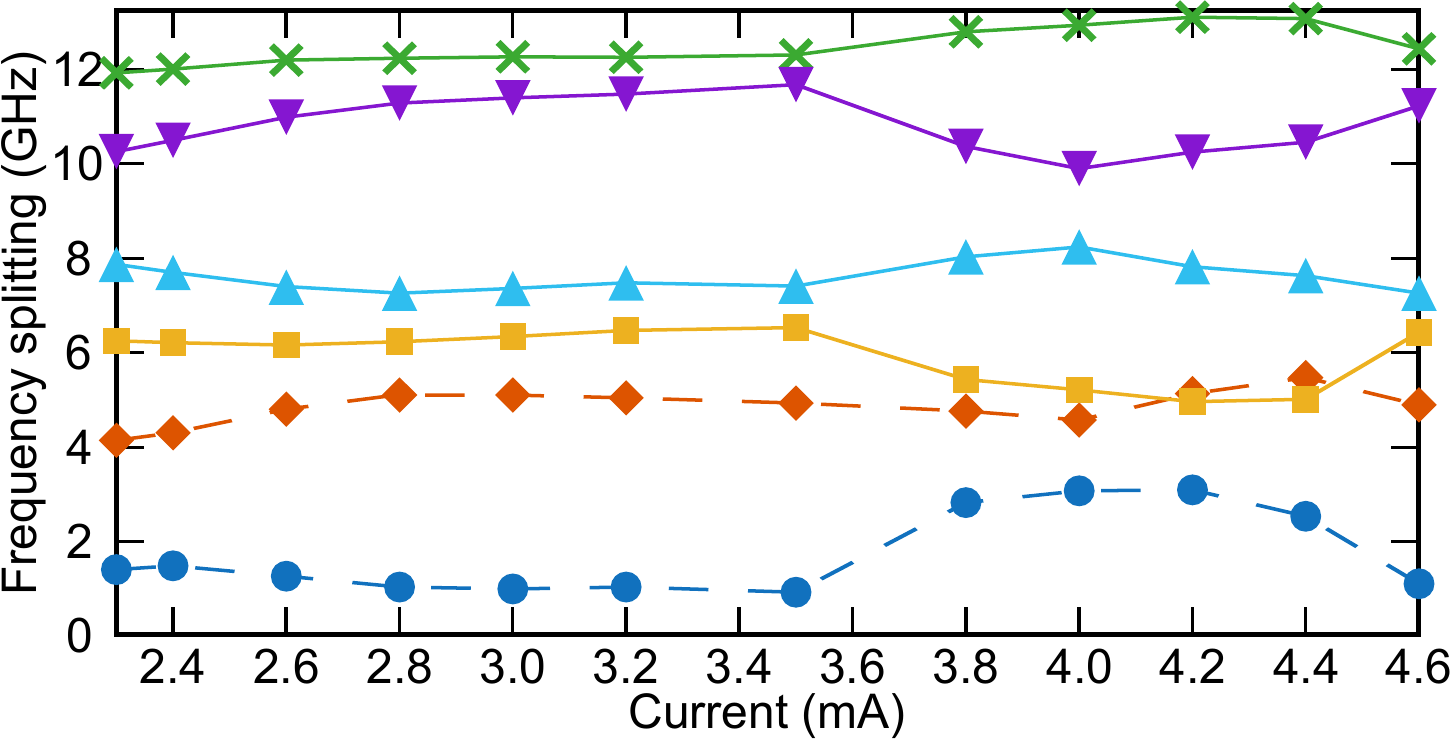}
	\caption{Frequency splittings between the modes of the LP$_{11}$ group in the range 2.3 to 4.6~mA. The symbols for mode pairs are the same as in Fig.~\ref{Figure2}.}
	\label{Figure3}
\end{figure}
\begin{figure}[!t]
	\centering
	\includegraphics[width=\columnwidth]{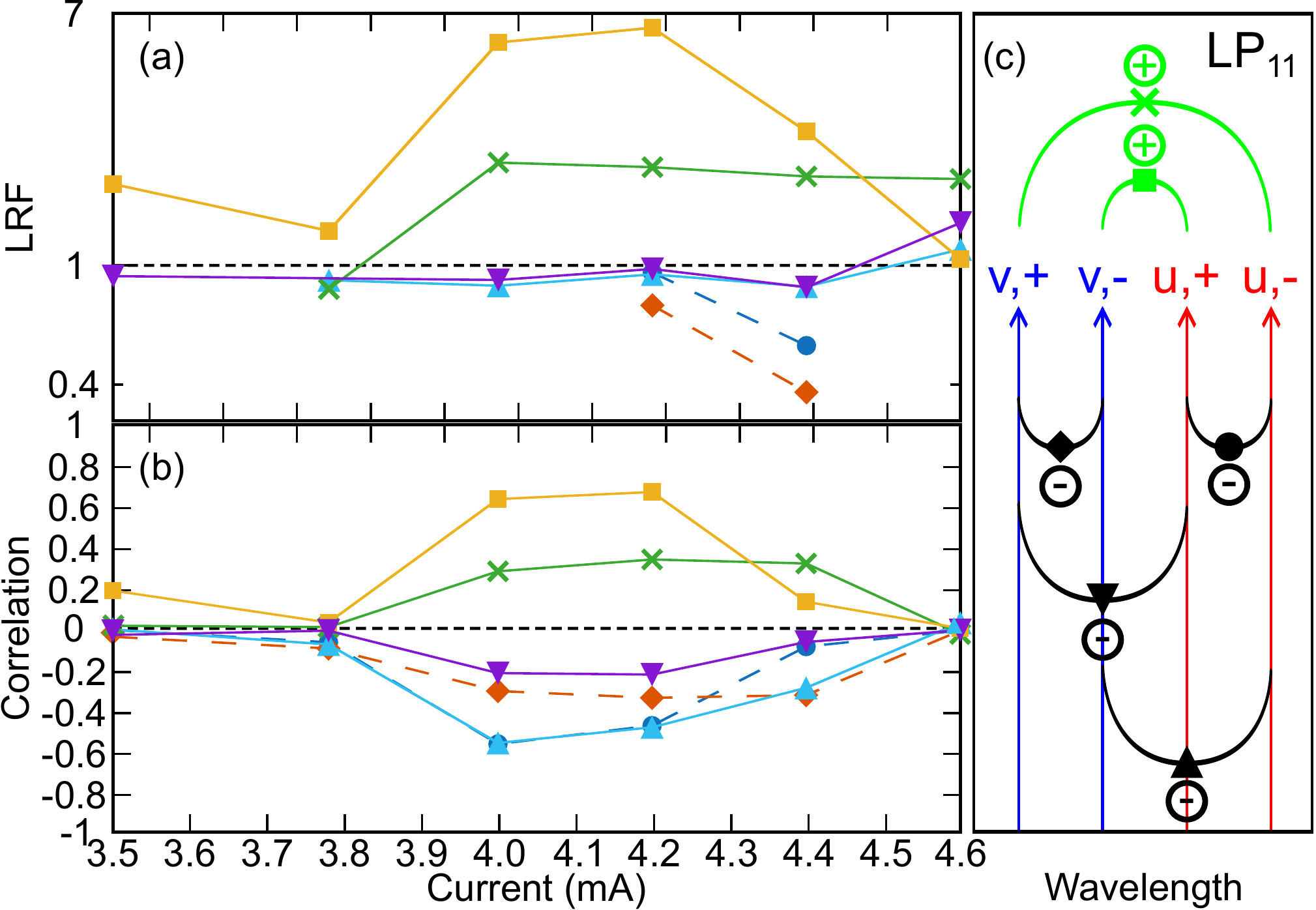}
	\caption{(a) Linewidth reduction factors for the LP$_{11}$ mode group. Cases for which the linewidth cannot be reliably determined are omitted. (b) Correlations between the reconstructed phase fluctuations of the LP$_{11}$ modes. (c) Illustration of the typical correlation pattern observed between 3.8 and 4.5~mA, with green (black) curves indicating positive (negative) phase fluctuation correlations. Colors and symbols are the same as in Fig.~\ref{Figure2}.}
	\label{Figure4}
\end{figure}
\indent
Next we consider the beat notes between members of the LP$_{11}$ mode group with different polarization, indicated by solid black lines in Fig.~\ref{Figure2}.
We define the polarization frequency splitting (PFS) as the frequency separation between modes of the same TM group with different polarization states. This splitting originates partly from the birefringence of the semiconductor material, which induces a frequency splitting between orthogonally polarized passive cavity modes \cite{willemsen2000anatomy,van1998strain}. However, nonlinear polarization dynamics can further modify the PFS \cite{panajotov2000impact,van1998strain,van1998polarization}. In addition, the OFS between modes with different orientation, which can be influenced by cavity asymmetries \cite{sassiya2026relative,debernardi2002influence}, further modifies the observed PFS. Consequently, four different PFS values can arise from the combinations of two polarization states and two transverse-mode orientations within the LP$_{11}$ mode group.\\
\indent
Figure~\ref{Figure3} plots the evolution of the PFSs (solid lines) and the OFSs (dashed lines) for the LP$_{11}$ mode group with current. Some splittings vary by more than 2~GHz as also seen in the RF-spectrum in Fig.\ref{Figure1}(b). Hence, the PFSs should not be considered as constants but as quantities that depend on the TM group, the current and possibly other parameters like temperature. Such a strong current dependency of the splittings suggests that the effective asymmetries and anisotropies experienced by the TMs evolve with the operating conditions, possibly through current-induced modifications of the carrier and temperature distributions. Consequently, the intermodal spacings are continuously reorganized with current, which may strongly modify the conditions for modal interactions and collective dynamics. However, between 3.5 and 3.8~mA, the splittings vary fast and in a non-monotonic fashion, which implies that their variation is not only thermally induced. These variations coincide with an increase in the NL observed in Fig.~\ref{Figure1}(c), possibly because the RF spectrum features a larger number of beat notes.\\
\indent
In addition to variations of the frequency of beat notes due to changes in the lasing mode splittings, we observe a pronounced narrowing of several beat notes, with linewidths approaching 50~MHz around 5~GHz at 4.2~mA. To quantify this effect, Fig.~\ref{Figure4}(a) plots the linewidth reduction factors (LRFs) for the LP$_{11}$ mode group, which are defined as $F_{r} = (\Gamma_m+\Gamma_n)/(\Gamma_b)$ where $\Gamma_m, \Gamma_n$ and $\Gamma_b$ are the linewidths (full width at half maximum) of the lasing modes $m$, $n$ and the resulting beat note, respectively \cite{bittner2025spontaneous} (see Fig. S1 \cite{SupplementalMaterial}). The LRF provides a measure of the correlation between the phase fluctuations of a pair of lasing modes, and assuming Gaussian phase fluctuations can be approximated as \cite{bittner2025spontaneous}
\begin{equation}
	F_r = \left[ 1 - 2 \frac{\sqrt{\Gamma_m \Gamma_n}}{\Gamma_m + \Gamma_n} \rho_{mn} \right]^{-1}
	\label{rho_LRF}
\end{equation}
where $\rho_{mn}$ is the Pearson correlation coefficient of the phase fluctuations. Hence positive (negative) correlations result in $F_r > 1$ ($F_r < 1$), and 
the lower bound for $\rho_{mn} = -1$ is $F_r = 0.5$. However, in practice some LRF values are below 0.5. Such deviations may arise when the phase fluctuations no longer follow Gaussian statistics.\\
\indent
Therefore, to investigate the phase fluctuations, we directly reconstruct the time-dependent phases of each mode using the heterodyne measurement setup shown in \ref{Figure1}(a). The VCSEL emission is combined with a narrow-linewidth tunable laser (TL), producing heterodyne beat notes at the frequency differences between each VCSEL mode and the TL \cite{bittner2025spontaneous}. Here, the TL frequency is chosen such that only the beat notes involving the LP$_{11}$ mode group lie within the detection bandwidth. Following \cite{bittner2025spontaneous}, we reconstruct the time-dependent phases using the Hilbert transform, obtain the fluctuations as their temporal derivative, and calculate the Pearson correlation coefficient $\rho_{mn}$ of the fluctuations. A typical heterodyne RF-spectrum and the details of the data analysis are found in Appendix~\ref{AppendixC}. 
\\
\indent
Figure~\ref{Figure4}(b) shows the phase fluctuation correlations between the LP$_{11}$ lasing modes. Correlations as high as 70\% and as low as -60\% are obtained. We note that the evolution of the LRFs in \ref{Figure4}(a) and correlation coefficients in \ref{Figure4}(b) is very quantitatively consistent. Figure~\ref{Figure4}(c) shows a schematic of the typical correlations inside the LP$_{11}$ mode group. It is important to note that the pairs with positive and negative correlations are consistently organized. It is remarkable to observe such a collective phase synchronization between a group of lasing modes in a regime of chaotic dynamics. Indeed, the fact that strong correlations are observed exactly between 3.8 and 4.5~mA where the NL is highest is a clear indication that this collective phenomenon is linked with spatial rotation of the (1,1,u) modes and with the emergence of chaos. \\
\begin{figure}[!t]
	\centering
	\includegraphics[width=\columnwidth]{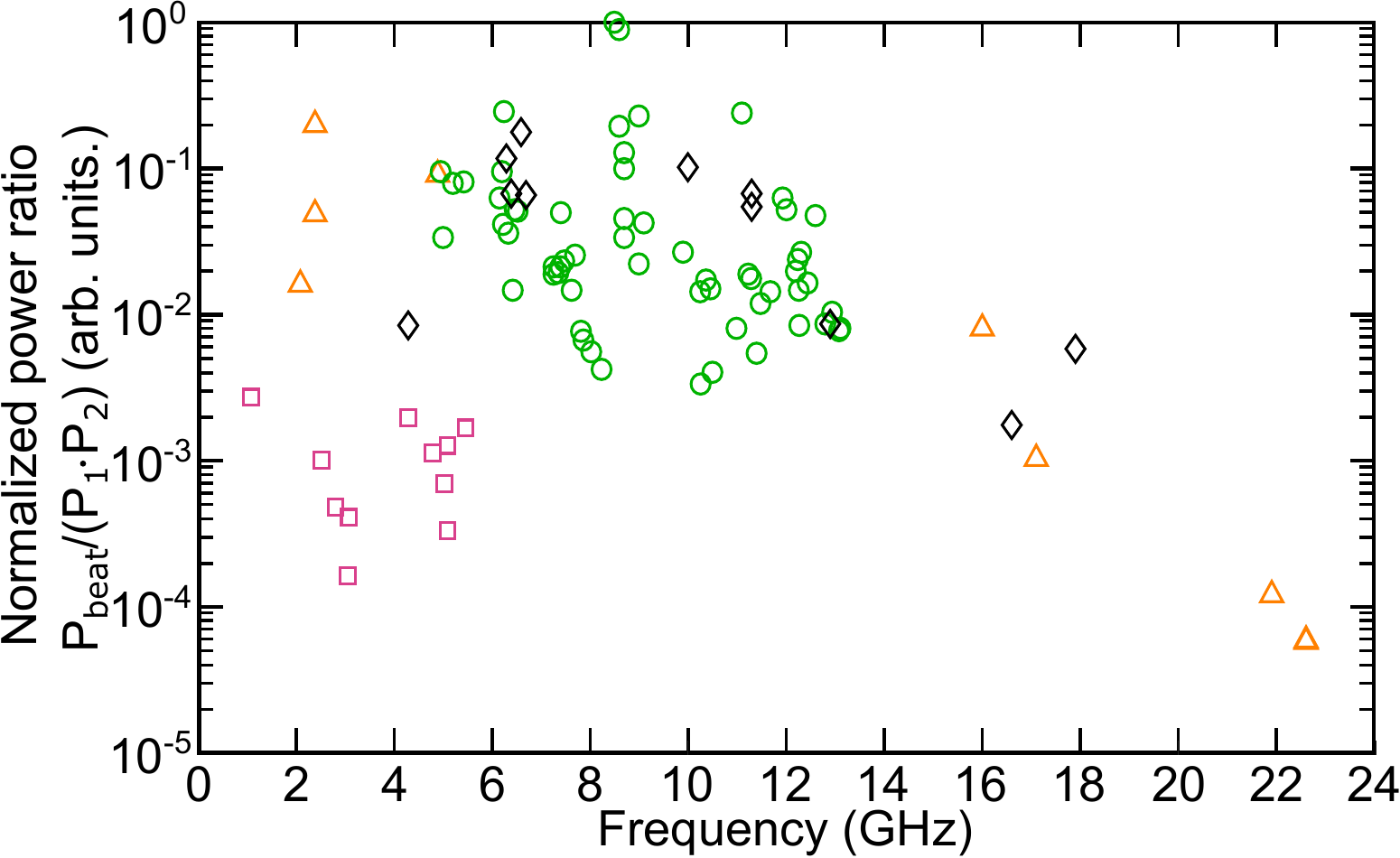}
	\caption{Ratio of RF beat-note power to the product of the corresponding lasing-mode powers as function of beating frequency for all identified beat notes between 2.0 and 5.0~mA. Four combinations of polarization state and TM group are distinguished: same polarization and same TM group (OFSs, magenta squares), same polarization and different TM groups (orange triangles), different polarizations and same TM group (PFSs, green circles), and different polarizations and different TM groups (black diamonds). The magenta squares and green circles include, but are not limited to, the splittings shown in Fig.~\ref{Figure3}.}
	\label{Figure5}
\end{figure}
\indent
To further investigate the role of mode interactions, we examine the relative strength of the RF beat notes for different combinations of TMs and polarizations. Figure~\ref{Figure5} shows the normalized ratio of RF beating power (NPR) to the product of the corresponding lasing-mode powers, $P_{\mathrm{beat}}/(P_1P_2)$, as a function of the beating frequency for all identified beat notes and all TMs between 2.0 and 5.0~mA. The polarization splittings within the same TM group (green circles) remain clustered around 9~GHz which we call the mean PFS of the device. Similarly, the OFS (magenta squares) are concentrated at lower frequencies. By contrast, the beat notes between modes of different TMs (black diamonds and orange triangles) extend over a much broader frequency range.\\
\indent
The inter-TM beat notes, which were not considered in the previous analyses, reveal a clear dependency of the NPR strength on frequency. At frequencies below the mean PFS, their NPR is similar to that of the PFSs. In contrast, as the beating frequency increases from approximately 14 to 22~GHz, the NPR progressively decreases. This behavior suggests that large frequency separations between TMs are accompanied by a reduced effective beat note power. Additional experimental results seem to show that the frequency delimiting this decrease is related to the mean PFS. \\
\indent
Figure~\ref{Figure5} also highlights different routes for tailoring the dynamics of a VCSEL. Tuning the PFS primarily modifies the spectral position of the strongest beat notes and may therefore affect the intensity fluctuations and relative intensity noise (RIN) spectrum. Conversely, beat notes involving different TMs provide substantially higher RF frequencies, reaching more than twice the mean PFS in the present device. Increasing their contribution by increasing the mean PFS could therefore enable to extend the useful chaos bandwidth of the laser.\\
\indent
In conclusion, we have revealed the relations between modal organization and the emergence of chaos in a free-running BA-VCSEL, where an abrupt TM reorientation changes mode splittings, resulting in different mode interactions and changes of the chaotic dynamics. The simultaneous changes in spatial mode organization, mode frequency splittings, chaotic dynamics, and phase fluctuation correlations demonstrate that these properties are intimately interconnected and strongly depend on the pump current. The observation of similar transitions at different currents, temperatures, and for different VCSELs, as well as the recent observation of spontaneous phase locking in an edge-emitting BA laser \cite{bittner2025spontaneous}, suggests that these mechanisms are robust and generic, and may extend to a broader class of BA lasers. \\
\indent
Beyond these observations, our results highlight the importance of engineering the modal organization to control laser dynamics and chaos. Increasing the mean PFS can extend the chaotic bandwidth, while tailoring the frequency separations between TMs can shift excess RIN beyond a desired modulation bandwidth \cite{rimoldi2026near,rimoldi2024impact}. Spatial overlaps between modes provide another degree of freedom for controlling modal interactions. In this context, asymmetric cavity geometries \cite{lu2025shaping, lu2024parallel, Brejnak2021} offer a promising route to simultaneously engineer mode profiles, frequency splittings, and nonlinear interactions. The potential of cavity geometry to control laser dynamics has already been demonstrated in BA edge-emitting lasers, where asymmetric cavities can suppress spatio-temporal instabilities \cite{bittner2018suppressing, Kim2023b}. Extending such approaches to BA-VCSELs could open new possibilities for designing multimode semiconductor lasers with tailored chaotic dynamics and enhanced bandwidth, or reduced RIN.

\bibliography{ChaosComprehension_V4}
\clearpage
\onecolumngrid
\section*{End Matter}
\twocolumngrid

\setcounter{secnumdepth}{1}
\appendix

\section{Comparison between the complete optical and RF-spectrum}
\label{AppendixA}
\begin{figure}[!t]
	\centering
	\includegraphics[width=\columnwidth]{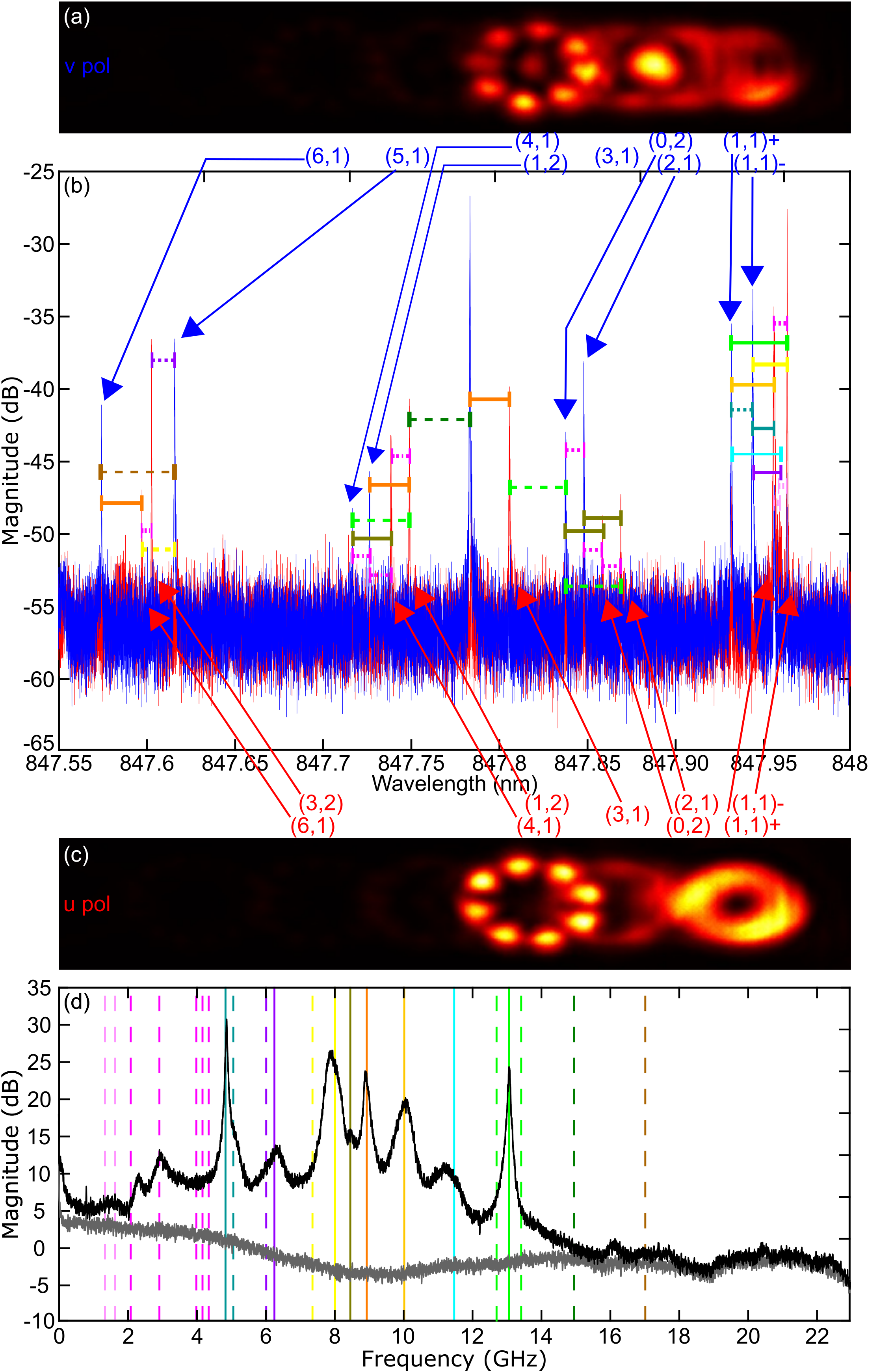}
	\caption{Comparison of optical and RF-spectrum at 4.2~mA. (a) Spatio-spectral image for v-polarization, (b) optical spectrum, (c) spatio-spectral image for u-polarization, and (d)~RF-spectrum. The colored lines indicate the frequency splitting between modes in (b) and the corresponding RF beating frequencies in (d)
	As in Fig.\ref{Figure2}, colored lines connect optical-mode frequency splittings	to the associated RF beating frequencies. Solid lines indicate beating between modes of the same transverse order and different polarizations; dashed lines indicate any other mode pairs. For spatio-spectra images, intensity goes from black to white.}
	\label{Figure1_EM}
\end{figure}
\begin{figure}[!t]
	\centering
	\includegraphics[width=\columnwidth]{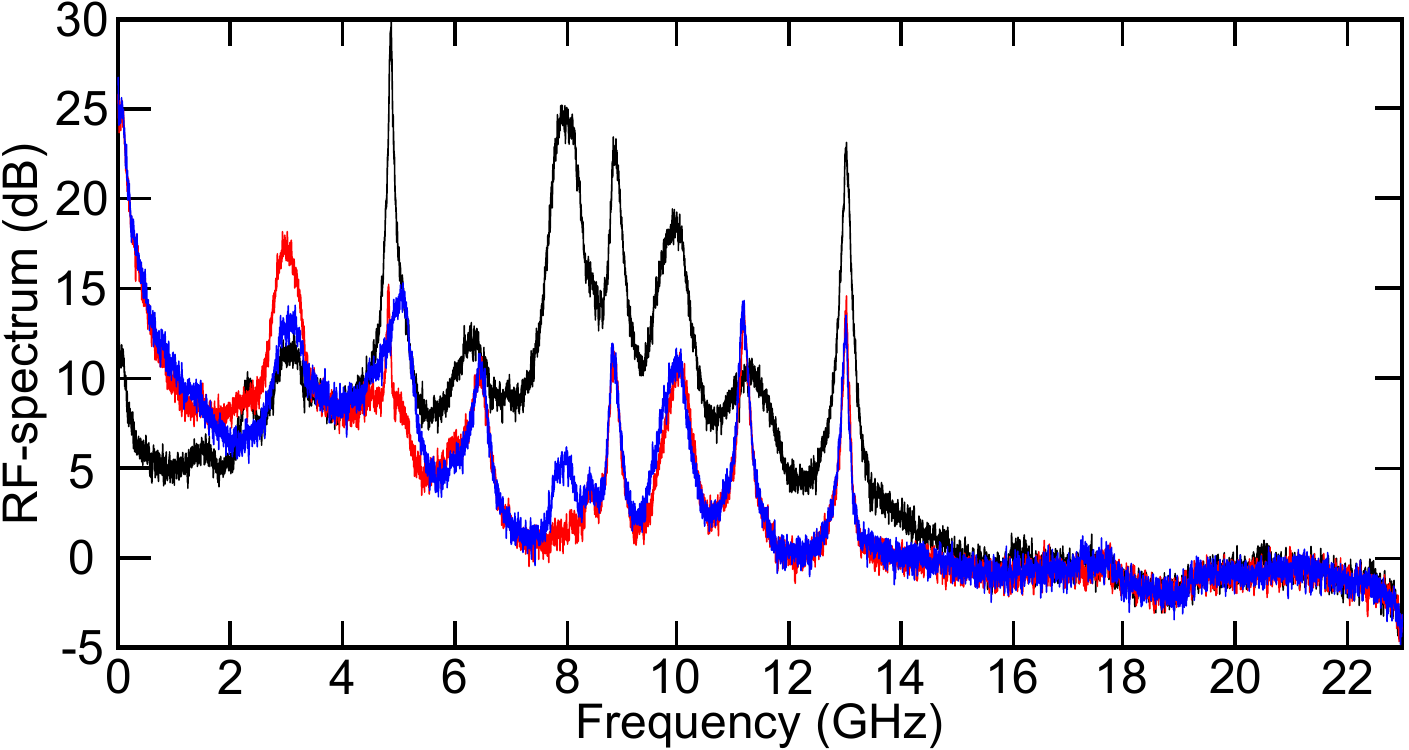}
	\caption{RF-Spectra measured at 4.2~mA with the entrance polarizer of the optical isolator parallel to the u- (red) and v-polarization axis (blue) and at 45$^\circ$ with respect to both (black).}
	\label{Figure2_EM}
\end{figure}
\indent
As shown in Fig.~\ref{Figure1_EM}, all peaks in the RF-spectrum can be explained as beat notes between pairs of optical modes, though we do not find significant peaks in the RF-spectrum at all possible beat frequencies. The increasing number of beat notes between 3.8 and 4.4~mA therefore contributes to the progressive enrichment of the RF-spectrum and may partly account for the observed enhancement of the noise limit. This evolution is accompanied by a global increase in the RF-spectral level, which is also consistent with an increase in total RF-power. Interestingly, several distinct TM groups, such as LP$_{3,1}$, LP$_{1,2}$, and LP$_{6,1}$, exhibit very similar PFSs. This suggests that the frequency splittings do not evolve independently, but may undergo a collective reorganization that tends to bring several beating PFSs close to one another. This organization persists over a finite current range. It first appears at 4.2~mA for the TM groups LP$_{3,1}$, LP$_{1,2}$, and LP$_{6,1}$, which exhibit similar PFS values. At 4.4~mA, the TM groups LP$_{0,2}$ and LP$_{2,1}$ display splittings comparable to the other three, and the LP$_{0,1}$ group emerges at 4.6~mA with a PFS close to that of the other mode groups. Beyond this point, the organization disappears as a strong modal reorganization is observed. This behavior is therefore not maintained over the entire current range, consistent with the fact that the frequency splittings of the different mode groups can vary substantially with injection current.\\

\section{RF-spectra for different polarizations}
\label{AppendixB}
\indent
Figure~\ref{Figure2_EM} shows a comparison between the RF-spectrum with the entrance polarizer of the OI at 45$^\circ$, allowing both polarization components to pass, as well as the RF-spectra for only u- or v-polarization. First, this confirms that the beat notes in the RF-spectra stem from the intrinsic dynamics of the VCSEL rather than beating of the two polarizations on the photodetector because all beat notes exist in all three spectra. Furthermore, we note that some frequency components are of higher/lower amplitude in the RF-spectrum at 45$^\circ$ compared to the other two. This may indicate that an inphase or antiphase intensity dynamics of the two polarizations may exist in the VCSEL \cite{arahata2015inphase}.
\section{Heterodyne measurements and Hilbert transform phase reconstruction}
\label{AppendixC}
\begin{figure}[!t]
	\centering
	\includegraphics[width=\columnwidth]{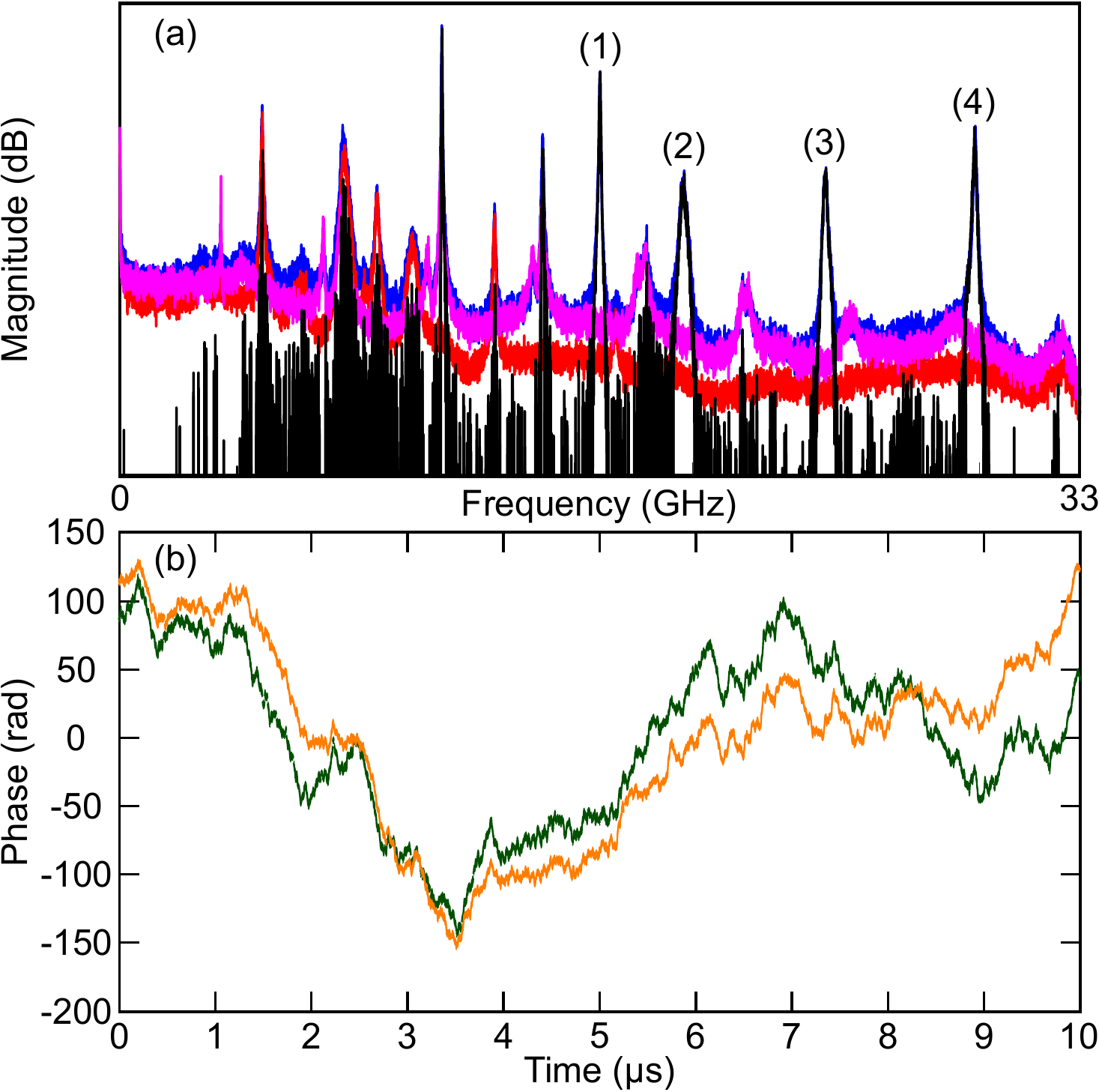}
	\caption{(a) RF-spectra for the VCSEL and the reference laser together (blue), only the VCSEL (red), only the reference laser (magenta) and the heterodyne residual (black) at 4.2~mA. The peaks resulting from the heterodyne measurements between the VCSEL and the reference laser are indicated with numbers (1) to (4). (b) Time-dependent phase reconstruction of the modes (1,1,-,u) [peak (2)] (green) and (1,1,+,v) [peak (3)] (orange) at 4.2~mA.}
	\label{Figure3_EM}
\end{figure}
\indent
We consider a heterodyne beat note between the mode $m$ of the VCSEL and the single mode $r$ of the TL. Its temporal evolution can be written as 
\begin{equation}
	P_{mr} = 2A_mA_r\cos{(\Delta\omega_{mr}t + \phi_{mr})}
	\label{HeterodyneBeating}
\end{equation}
where $A_m$ and $A_r$ denote the electric field amplitudes, $\Delta\omega_{mr} = \omega_m - \omega_r$ is the angular frequency difference and $\phi_{mr} = \phi_m-\phi_r$ is the phase difference. In the RF-spectrum, this heterodyne beating is associated with a peak around the frequency $f_{mr} = \Delta\omega_{mr}/(2\pi)$. Hence, we can isolate the corresponding RF component with an appropriate filter. Then, applying the Hilbert transform to the filtered time trace yields the phase $\theta_{mr}(t) = \Delta\omega_{mr}t + \phi_{mr}$ \cite{bittner2025spontaneous}. Removing the average derivative of $\theta_{mr}(t)$ and neglecting the phase fluctuations of the TL, which is acceptable since the linewidth of the TL ($<1$~MHz) is well below the linewidth of the VCSEL modes, we obtain the phase variation of the mode $m$ as
\begin{equation}
	\phi_m(t) \approx \theta_{mr}(t) - t \left\langle\frac{d\theta_{mr}}{dt}\right\rangle_t \, . 
\end{equation}
\indent
However, we have to assume that the original signal input to the Hilbert transform is of the correct form in Eq.~(\ref{HeterodyneBeating}). In theory, the result of a heterodyne beat note does have the required form, but in our experiment, additional peaks may spectrally overlap and lead to a wrong reconstruction. As shown in Fig.~\ref{Figure3_EM}(a), the reference laser and the VCSEL both have intrinsic dynamics that generate peaks in the RF-spectrum. The peaks resulting from the heterodyne measurements between the LP$_{11}$ mode group of the VCSEL and the reference laser are indicated with numbers. The frequencies of these peaks have been carefully chosen by adjusting the TL wavelength as to not have any overlap with any other strong peaks. This should ensure the beat notes have the form of Eq.~(\ref{HeterodyneBeating}). To keep only these components, spectral filters are applied on each of these heterodyne beat notes to spectrally isolate them. In our case, the filters are around 1~GHz wide, leading to timescales for the reconstructed phase dynamics around 1~ns.\\
\indent
Moreover, the reconstructed phase dynamics can suffer from phase slips \cite{bittner2025spontaneous}. Indeed during the time of the measurement (10~$\mu$s in our case), the instantaneous frequency may leave the bandwidth of the filter, leading to a near-zero intensity reconstructed by the Hilbert transform and an undefined phase. This leads to spurious jumps in the reconstructed phase. Hence these phase slips need to be removed, but removing too many will deteriorate the evaluation of the correlation. The number of phase slips can be reduced by improving the SNR as noted in Ref.~\cite{bittner2025spontaneous}. In our case, we improved it by increasing the power of the reference laser and reached phase reconstructions with less than a fraction of a percent of the time trace containing phase slips. This allows for a very accurate reconstruction of the phase even though the reconstructed phase fluctuation correlation will still generally be a bit lower than the actual phase fluctuation correlation due to measurement noise. Figure~\ref{Figure3_EM}(b) shows the time-dependent phase reconstructions for the (1,1,-,u) and (1,1,+,v) modes. We observe a very strong positive correlation of 0.67 between the phases of the modes, demonstrating phase locking.

\clearpage
\onecolumngrid
\section*{Supplementary Materials}
\twocolumngrid

\begin{figure}[!h]
	\centering
	\includegraphics[width=\columnwidth]{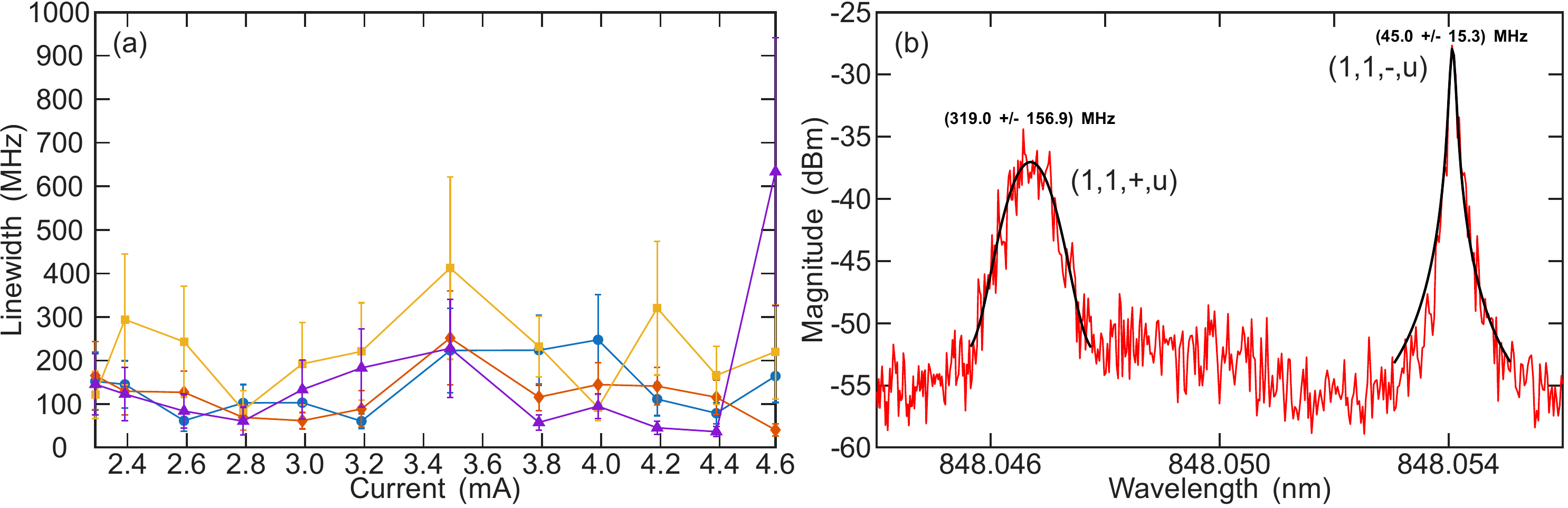}
	\caption{(a) Evolution of the linewidths (full width half maximum) for the modes (1,1,+,v) (blue circle), (1,1,-,v) (orange diamond), (1,1,+,u) (yellow square) and (1,1,-,u) (puprle triangle) between 2.3~mA and 4.6~mA. (b) Magnification of the optical spectrum at 4.2~mA on the LP$_{11}$ mode group for u-polarization. The linewidths and their uncertainties of both lasing modes are indicated above said lasing modes. Uncertainty and error bars represent one standard deviation of the linewidths obtained from repeated Voigt fits.}
	\label{Figure1_SM}
\end{figure}

\setcounter{secnumdepth}{1}
\appendix
\indent
Figure~\ref{Figure1_SM}(a) plots the evolution of the linewidths for the different lasing modes in the LP$_{11}$ mode group betwenn 2.3 and 4.6~mA. These linewidths correspond to the full width half maximum (FWHM) calculated using a Voigt fit \cite{thompson1987rietveld}. Voigt profiles are used to fit the lasing modes, as some exhibit predominantly Gaussian rather than Lorentzian lineshapes, as shown in Fig.~\ref{Figure1_SM}(b). Indeed, the point spread function (PSF) of our OSA is Gaussian-like and, as discussed in the manuscript, some optical phases do not possess a gaussian distribution and hence do not lead to a traditionnal Lorentzian shaped peak in the optical spectrum. Furthermore, the uncertainty and error bars represent one standard deviation of the linewidths obtained from repeated Voigt fits on spectra generated by randomly resampling the fitting residuals \cite{baty2015toolbox}.\\
\indent
First, one can note that the linewidth of the LP$_{11}$ mode group lie between 50 and 650~MHz. Also, a strong increase in the linewidths of some modes can be observed at 3.5 and 4.6~mA because at these currents the (1,1,u,+) and (1,1,u,-) modes are near-degenerate which results in a larger linewidth estimation. Also, in these cases, the error bars are significantly larger as it gets harder to distinguish between both lasing modes. Lastly, the linewidths of the lasing modes vary significantly over this current range, reflecting substantial changes in both their intrinsic dynamics and optical powers.

\end{document}